\documentclass[sigconf,nonacm]{acmart}

\usepackage{booktabs}
\usepackage{array}
\newcolumntype{L}[1]{>{\raggedright\arraybackslash}p{#1}}
\usepackage{xspace}
\newcommand{\hpcnav}{\texttt{hpcnav}\xspace}
\newcommand{\HN}{HPC Navigator\xspace}
\newcommand{\gpuh}{GPU-hours\xspace}

\usepackage{etoolbox}
\makeatletter
\apptocmd{\@mkauthors}{%
  \global\setbox\mktitle@bx=\vbox{\noindent\unvbox\mktitle@bx\par
    \vspace{0.6\baselineskip}%
    {\centering\normalsize
     \href{https://github.com/Sydney-Informatics-Hub/hpc-navigator}{%
       \raisebox{-0.1\height}{\includegraphics[height=1em]{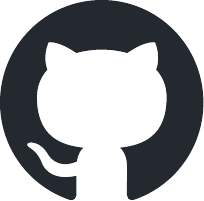}}%
       \hspace{0.3em}Repository}\par}%
    \vspace{0.4\baselineskip}}%
}{}{\PackageWarning{main}{Could not add the repository link}}
\makeatother

\renewcommand\footnotetextcopyrightpermission[1]{}

\begin{document}

\title{HPC Navigator: A Researcher's App for Using Shared GPU Clusters with AI Agents}

\author{Sebastian Haan}
\orcid{0000-0002-5994-5637}
\affiliation{%
  \institution{Sydney Informatics Hub, The University of Sydney}
  \city{Sydney}
  \country{Australia}}
\email{sebastian.haan@sydney.edu.au}

\begin{abstract}
Researchers without cluster expertise increasingly use AI agents to work on shared GPU clusters. An instruction file can teach an agent the cluster's rules, but cannot enforce them or show the researcher what the agent did. \HN is a researcher-facing application between agent and scheduler. It contains no AI: the agent interprets requests, while \HN provides tested commands, enforced rules, a record of every action, and cluster facts in plain words for both agent and researcher. Its four goals are accessibility, transparency, efficiency and safety by default. 
Large requests require the researcher’s fingerprint or password in a system dialog the model cannot answer. Guards inside jobs stop crash loops, limit runaway jobs and preserve work, while a dashboard beside the agent shows what it did and why.
Cluster knowledge is stored as sourced data in two forms: entries read by code and how-to pages read by the agent before it acts. With the researcher’s approval, an agent can add or correct a page or adapt \HN to a changed cluster without modifying its protected core.
We demonstrate \HN on a production Run:ai cluster with NVIDIA H200 GPUs and estimate the \gpuh at stake per incident. Its adapter and layered knowledge system provide a path to other schedulers, sites and research fields as they are added and tested. 
\end{abstract}


\maketitle

\section{Introduction}
\label{sec:intro}

\begin{figure*}[t]
  \centering
  \includegraphics[width=\textwidth]{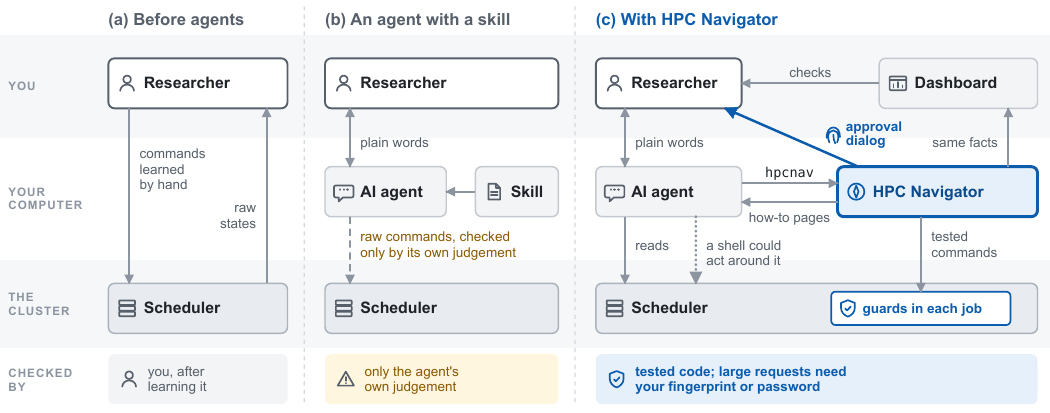}
  \caption{Three ways to reach a cluster. Rows show where each part runs; the bottom row says
  what checks a command. (a) The researcher learns the scheduler. (b) An agent taught by a skill
  writes the commands; only its own judgement checks them (dashed). (c) The agent reads the
  same know-how as pages and acts through \HN, which runs tested commands, puts guards in each
  job on the cluster, shows the same facts on a dashboard and asks the researcher, not the
  agent, to approve large requests. An agent with a shell could still act around it (dotted).}
  \label{fig:then-now}
\end{figure*}

A biologist fine-tuning a protein language model does not want to learn Kubernetes. Until recently, there was little choice: a shared GPU cluster speaks in scheduler commands and raw states, and the researcher had to learn both or ask someone who had (Fig.~\ref{fig:then-now}a). Coding agents such as Claude Code and Codex changed that. They run commands on the researcher's laptop, letting the researcher ask in plain words while the agent writes the scheduler commands (Fig.~\ref{fig:then-now}b).

This solves the language problem but exposes others. Some are as old as shared clusters. Schedulers apply defaults a newcomer cannot see: Kubernetes re-creates a failed pod, so a crashing training script holds its GPU through every retry. A pod can hang on start-up with its GPU allocated, and a GPU can spend hours waiting on a single CPU core. Preemption sends SIGTERM to a shell that may never pass it on, so the checkpoint never runs. Logs of re-created pods vanish, and raw states mislead: between retries, a crashing job reads as pending. Other problems come with the agent. A skill file or an \texttt{AGENTS.md} can teach it the cluster's rules, and a capable model may follow them, but nothing checks that it did. A single slip can hold GPUs or stop a colleague's job. The agent sees the cluster only while someone is chatting, and what it learns ends with the chat. Meanwhile, the researcher responsible for the project's GPU allocation cannot see what the agent submitted, stopped or retried.

\HN rests on a division of labour. The agent keeps what it does well: interpreting requests, explaining results in context, applying its know-how and editing the researcher's code. \HN holds what software holds better: tested and enforced rules, a record that outlives the chat, and cluster facts and know-how that the person and agent share and can both extend (Fig.~\ref{fig:then-now}c). It has no AI inside, works with any agent that can run a command, and works without one. It serves the researcher whose job is waiting, rather than the centre that runs the cluster, and pursues four goals:
\begin{itemize}
  \item \textbf{Accessible:} use the cluster without learning the scheduler or command line.
  \item \textbf{Transparent:} see what jobs, agents and data are doing, and check what the agent reports.
  \item \textbf{Efficient:} waste fewer \gpuh and size jobs to their work.
  \item \textbf{Safe by default:} an agent cannot overspend or act without consent, and work survives crashes and preemption.
\end{itemize}

The design is scheduler-neutral. We demonstrate it on Apollo, a production Run:ai cluster of
NVIDIA H200 GPUs. The paper contributes:
\begin{enumerate}
  \item a researcher-facing design for agent use of shared GPU clusters, built on that division
  of labour (\S\ref{sec:design});
  \item human oversight enforced outside the model: approvals in a system dialog, guards inside
  each job that act with no agent present, and a protected core, motivated by the observation
  that agent applications' own confirmation prompts cannot be relied on (\S\ref{sec:safe});
  \item knowledge kept as data with its source, as entries the code reads and how-to pages the
  agent reads, in layers that a researcher extends through their agent with one approval, while
  inferred facts change no behaviour until confirmed (\S\ref{sec:knowledge}); and
  \item a demonstration on a production cluster: efficiency support from detection to fix
  (\S\ref{sec:efficient}), a per-incident model of the \gpuh at stake, and the status of each
  capability on the cluster (\S\ref{sec:apollo}).
\end{enumerate}

\section{Related work}
\label{sec:related}

\paragraph{Tools for centres and researchers.} Open XDMoD~\cite{xdmod} analyses resource use and job performance across a centre. ClusterCockpit~\cite{clustercockpit} monitors job-level performance and shows users their own jobs; it is closest in spirit to \HN, but focuses on performance counters. Princeton's Jobstats~\cite{jobstats} reports per-job efficiency, including GPU use, on Slurm, with notes recommending smaller requests. Open OnDemand~\cite{ondemand} gives a centre's users web and graphical interfaces to its clusters. Seqera Platform~\cite{seqera} shows Nextflow runs task by task, and the Run:ai interface~\cite{runai_metrics} shows each workload's GPU use. None brings this advice together with agent activity, approvals, checkpoints and transfers, or is designed for an agent to read. \HN aims to reuse their data rather than rebuild it; a Slurm adapter, for instance, could read Jobstats.

\paragraph{Agents and oversight.} Indirect prompt injection lets text an agent reads act as instructions~\cite{greshake2023}. Benchmarks such as AgentDojo~\cite{debenedetti2024agentdojo} and ToolEmu~\cite{ruan2024toolemu} show agents taking unsafe actions in simulated tool environments. \HN does not try to make the agent resist these attacks. It moves consequential decisions out of the agent's reach. Related systems also keep a person in the loop: IsolateGPT~\cite{hitl_wu2025isolategpt} isolates the apps of an agentic system and mediates their interactions outside the model, while Magentic-UI~\cite{hitl_mozannar2025magenticui} places action guards before consequential steps. \HN differs by binding each approval to a stated cost in GPUs and \gpuh, and accepting only a biometric or password, never words in a chat. Generative interface protocols such as A2UI~\cite{a2ui} and MCP Apps~\cite{mcp_apps} let an agent show a person cards and forms in the chat, assembled from components the host application trusts. \HN keeps its dashboard fixed instead: when the agent chooses what a person sees, the view is a weaker check on what the agent reports.

\paragraph{Instructions and enforcement.} Agent applications learn from files: a skill, a folder whose \texttt{SKILL.md} the agent loads when a task matches it~\cite{anthropic_skills}, or an \texttt{AGENTS.md} at a project's root~\cite{agentsmd}. Such files carry know-how well, and \HN generates both, but they cannot enforce it. Runtime enforcement can: AgentSpec~\cite{wang2025agentspec} enforces rules written in a small language at run time, Progent~\cite{shi2025progent} checks each tool call against a policy, and CaMeL~\cite{debenedetti2025camel} keeps untrusted data from steering an agent's control flow. \HN enforces at another place, in the commands that act on the cluster and inside each job, so its rules hold for any agent without a change to the agent's
runtime, and they keep acting when no agent is running.

\paragraph{Agents for HPC work.} Agents are also being built to run cluster jobs. Maple~\cite{hpcagent_wu2025maple} turns plain-language requests into launch commands for deep-learning training across clusters, schedulers and GPU types. A dispatch agent~\cite{hpcagent_sochat2026dispatch} prepares job specifications from textual instructions and submits them to heterogeneous clusters. Both help an agent prepare and launch work. \HN complements them by assuming the agent will sometimes be wrong and making its actions checkable, bounded and recorded.

\section{Design}
\label{sec:design}

\subsection{Principles}

Every screen and message should help a researcher decide what to do without needing to interpret cluster jargon. Five principles guide the design:
\begin{itemize}
  \item \emph{Give every number a verdict and one next step.} ``GPU busy 34\,\%'' is a fact; ``the GPU
  waits on data loading, set \texttt{num\_workers} to 8'' explains what it means and suggests an action. Charts and raw logs are one click away.
  \item \emph{Describe scheduler states in plain words.} ``Restarting after a crash (attempt 3)'' tells the researcher more than the \texttt{Pending} state reported by Run:ai.
  \item \emph{Give people and agents the same facts, with a way to check them.} The agent’s commands and the dashboard read from the same store. A job’s status also includes the scheduler’s own record, marked as data rather than instructions. Every verdict and failed check points to a read-only command showing its evidence, and the agent is instructed to check a diagnosis before relying on it.
  \item \emph{Be clear about uncertainty.} Every panel shows when its data was last updated, and every estimate states what it is based on.
  \item \emph{Keep the core independent of any one site.} Scheduler-specific names belong only in adapters and site folders. A test enforces that boundary.
\end{itemize}

\subsection{Architecture}

\begin{figure*}[t]
  \centering
  \includegraphics[width=\textwidth]{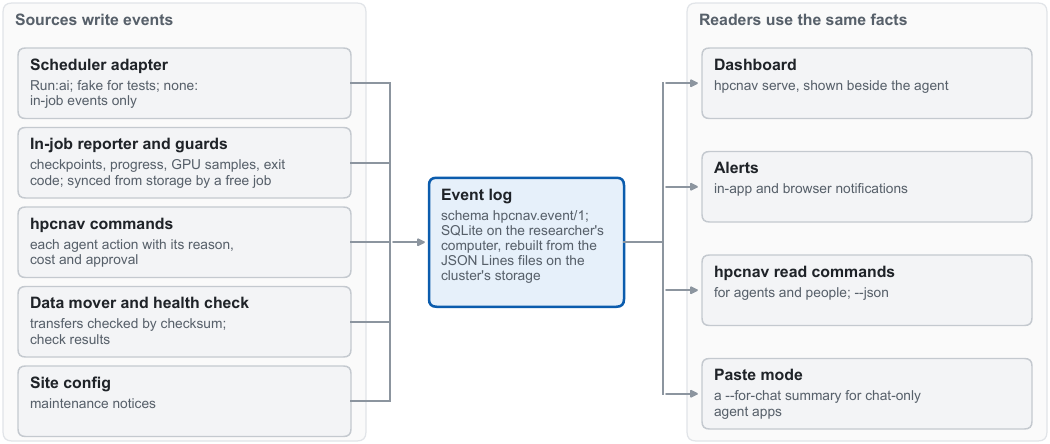}
  \caption{Architecture as built. Sources write events to one log; the dashboard, alerts, read
  commands and paste mode read the same facts.}
  \label{fig:arch}
\end{figure*}

All parts write events to one log and read from it (Fig.~\ref{fig:arch}). Events come from three sources: the scheduler adapter polls the researcher's workloads; a reporter inside each job writes checkpoints, progress, GPU samples and the exit code to a JSON Lines file on project storage; and each \hpcnav command records what it did and the reason the agent gave. The dashboard, alerts and agent-facing read commands consume these events. A paste mode prints a short summary with names and tokens removed for agents that can only chat.

Two choices leave the cluster untouched. \HN runs on the researcher's laptop with their credentials, requiring no service account or changes by the platform team. Events written inside jobs reach the laptop through a free, CPU-only check job that reads lines added since the last offset; the jobs need no network access. The local SQLite store can be rebuilt from the files on the cluster.

The scheduler sits behind a small adapter interface: list, describe, logs, GPU sample, submit, stop, free check job and storage use, plus flags for what the cluster supports. Jobs are described once in a neutral form (command, GPUs, CPUs, memory and expected hours), with a scheduler-specific section for anything else.

\subsection{Knowledge adaptation and customisation}
\label{sec:knowledge}

\begin{figure*}[t]
  \centering
  \includegraphics[width=\textwidth]{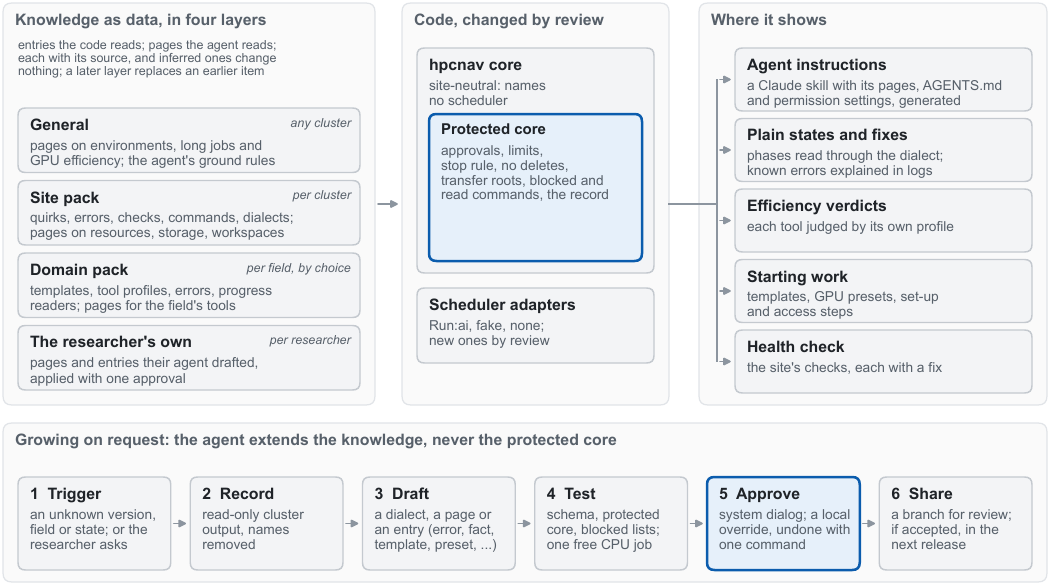}
  \caption{Knowledge adaptation and customisation. Knowledge is data in four layers, each holding
  entries that code reads and pages that the agent reads, each item with its source; a later
  layer replaces an earlier one item by item. Code, including the protected core, changes only
  through review. Below, the path by which the researcher's agent extends the knowledge with one
  approval; it cannot reach the protected core.}
  \label{fig:knowledge}
\end{figure*}

Much of what makes a cluster hard is knowledge, not code: that \texttt{/dev/shm} is 64\,MB unless requested otherwise, that \texttt{nproc} reports every host core inside an eight-core pod, or that a DNS error means the VPN has dropped. \HN keeps this knowledge apart from its code (Fig.~\ref{fig:knowledge}), so supporting a new site, scheduler version or field of research is mostly a matter of data.

The knowledge takes two forms. \emph{Entries} are structured data that code reads: a cluster's quirks, known errors and their fixes, health checks, scheduler commands blocked or allowed for reading, steps only a person may take (such as signing in), and \emph{dialects} that map each scheduler version's output to the neutral model through field paths, phase names and error patterns. \emph{How-to pages} are prose that the agent reads: short Markdown pages on, for instance, keeping a Python environment between jobs, checkpointing and resuming a long job, or measuring a slow job before changing it. The agent's instructions list the situations each page covers, and the agent reads the relevant page before acting. Pages use \hpcnav and refer to entries rather than restating them. Rules sit in code and entries, where they apply to every action; judgement sits in pages, where the agent can use it.

Both forms have four layers, read in order, with later layers replacing earlier entries of the same name: general knowledge for any cluster; a \emph{site pack} for each cluster; a \emph{domain pack} for a field of research, enabled by each researcher for their own work; and the researcher's own layer. A domain pack also provides starter jobs, tool profiles, known errors in the field's tools, and readers that turn a tool's trace into progress. The first pack, for bioinformatics, reports a Nextflow~\cite{nextflow} run's progress per sample rather than per pod.

Alongside these layers, an \emph{institution page} lists a university's facilities, who may use them and how to obtain an account. Apollo's general and site layers contain eight pages adapted from the cluster's onboarding guide~\cite{sih_guide}. A table maps each guide section to the entry or page that carries it, and a script identifies sections changed since that mapping, helping keep the two in step.

Every fact and page records its source: documentation, a cluster observation, a person's confirmation or an inference. Inferred facts are displayed but do not change behaviour until confirmed. The bioinformatics pack's six tool profiles are currently inferred, so they appear as evidence in verdicts without being applied. An inferred page is marked unconfirmed and is not given to the agent.

Entries and pages inform everything the researcher or agent sees: plain-language states and error explanations, efficiency verdicts, templates, GPU presets, health checks and agent instructions. Those instructions are generated as a Claude skill with its pages, an \texttt{AGENTS.md} for Codex, and recommended permission settings for both.

Code changes only through review: the site-neutral core, scheduler adapters and the core's protected safety rules (\S\ref{sec:safe}). Knowledge can grow on request. If a researcher asks the agent to remember how the lab builds its environment, or points out an error in a page, the agent can draft a page, a dialect or one of six small entries: a known error, site fact, starter template, GPU preset, transfer settings or scheduler setting. A tested process applies the change locally after one approval (\S\ref{sec:safe}). The agent receives it in its next session, one command can undo it, and a branch submitted for review lets an accepted addition reach everyone in the next release.

\section{Meeting the four goals}
\label{sec:goals}

This section considers each goal in turn and the problems identified in \S\ref{sec:intro} that it addresses.

\subsection{Accessible}
\label{sec:access}

The intended user is a domain scientist rather than a systems engineer: a biologist running off-the-shelf tools or a linguist fine-tuning a model, perhaps with no experience of schedulers, containers or terminals. For this researcher, accessible means getting started without a manual, running work without writing scheduler commands, and understanding what happens in terms of their own work. \HN assumes they use an agent application such as Claude Desktop or Codex, and that the agent types the commands.

\paragraph{Getting started.} Setup is a conversation. The researcher asks the agent to set up \HN, and \texttt{hpcnav setup} returns questions about the institution, cluster, access, project and folder, one at a time, for the agent to ask in the chat. It then writes the site settings, places the agent's instructions where the application reads them, and runs a health check. Nobody edits a file. Institution pages (\S\ref{sec:knowledge}) show newcomers their options before they choose. Signing in to the cluster remains the researcher's step by design.

\paragraph{Running work.} A researcher can choose a template on the dashboard, fill in a few fields, see the estimated cost and submit the job. Or they can describe the work to an agent, which prepares a short job specification (\S\ref{sec:design}). Templates from \HN and its domain packs include tasks such as a Nextflow pipeline or a batch of structure predictions, with safeguards built in (\S\ref{sec:efficient}). At submission, \HN applies settings a cluster expert would know to use: it saves output where it will survive the job, matches the number of software threads to the requested CPU cores, provides enough shared memory for data loading, and catches commands too long for the scheduler. The researcher need not manage these details.

\paragraph{Understanding what happens.} \HN explains a job's state in plain words rather than repeating the scheduler's label. For example, a job that appears to be waiting after failed starts is shown as ``Restarting after a crash''. A record written inside the job helps distinguish an interruption from a crash. Each state suggests one next step, such as ``Resubmit it, avoiding that node''. Logs explain familiar errors and how to fix them. If a job cannot start, \texttt{hpcnav doctor} checks access, sign-in, software versions, storage and whether the job's environment suits the cluster, giving one result and one fix for each check.

\paragraph{The paperwork around research.} \HN also prepares material researchers otherwise assemble by hand: monthly GPU use by project for grant reports, usage history for allocation applications, and a draft methods paragraph describing how each job ran.

\subsection{Transparent}
\label{sec:transparent}

An agent sees the cluster only while someone is chatting, the scheduler soon forgets finished jobs, and neither records what the agent did. Transparency therefore needs a history that outlives the chat and scheduler, a record of the agent's actions, and a view that puts both before the researcher.

\paragraph{History and alerts.} Events from jobs and the scheduler accumulate in the local store, keeping restarts, checkpoints, GPU use and exit codes readable after the scheduler has dropped a job. \texttt{hpcnav what-changed} lets an agent catch up at the start of a session without re-reading the cluster. Alerts flag what should not wait for the next chat: crash loops, stuck starts, idle GPUs, guards that fired and pending approvals.

\paragraph{The record.} Every \hpcnav command appends an \texttt{agent.action} event with the command, agent application, session and agent's stated reason. An activity page lists these actions beside the cluster's responses, filters them by agent and job, and offers one confirmed action to stop everything an agent started.

\begin{figure}[t]
  \centering
  \includegraphics[width=\columnwidth]{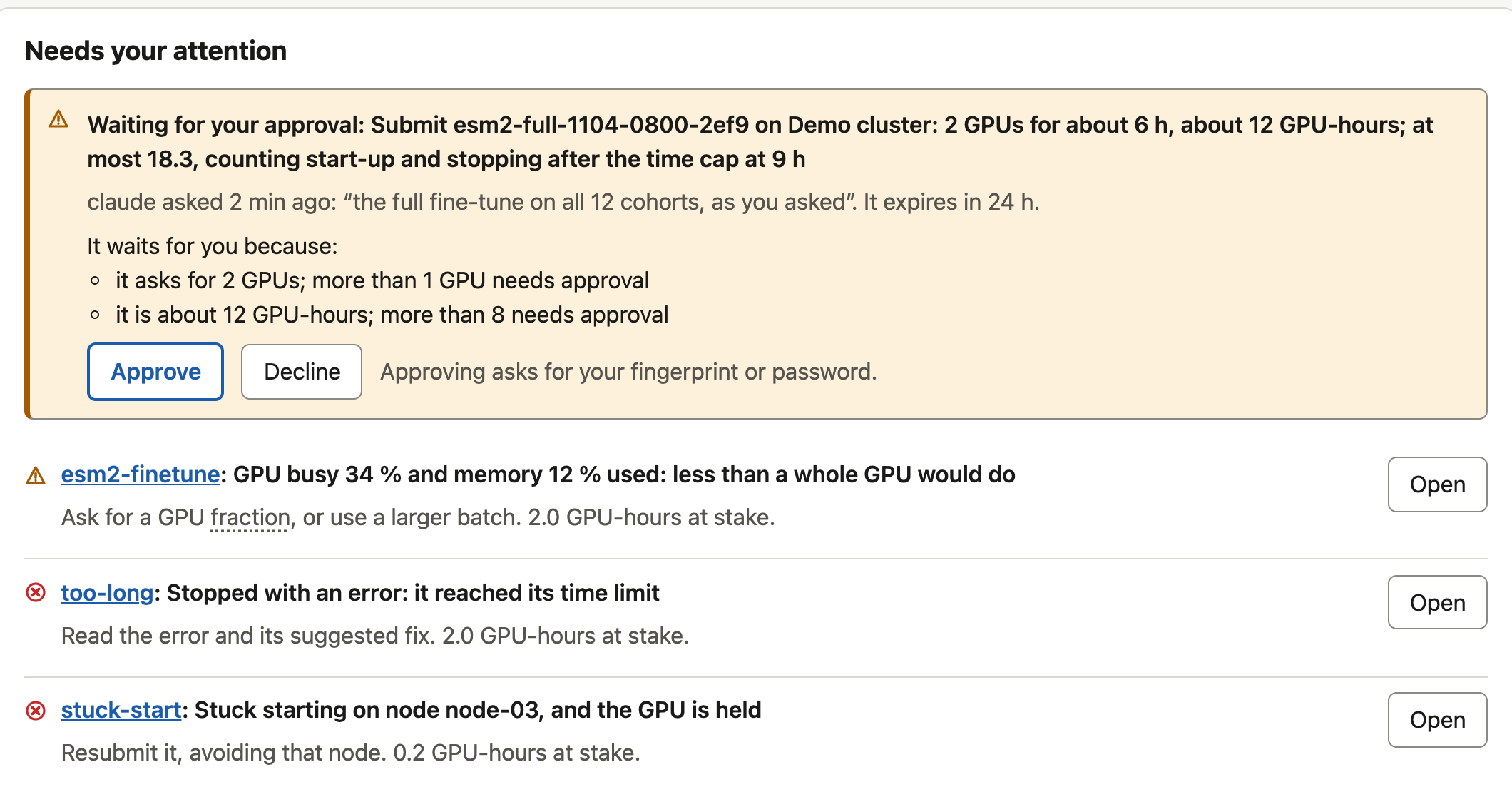}
  \caption{``Needs your attention'' on the dashboard's home page. A request waits for approval
  with its reasons; problems are ranked by the \gpuh at stake, each with one next step. Demo
  data.}
  \label{fig:dashboard}
\end{figure}

\paragraph{The dashboard beside the agent.} A dashboard nobody opens shows nothing, so the agent's instructions tell it to start \texttt{hpcnav serve} and open the page in its browser pane before its first command on the researcher's jobs. The home page (Fig.~\ref{fig:dashboard}) puts decisions first: requests awaiting approval, problems ranked by the \gpuh at stake, then jobs, agent actions and transfers. Every number shows its age.

\subsection{Efficient}
\label{sec:efficient}

GPU time is the scarcest resource on a shared cluster and, where use is charged, a cost to the researcher's grant. Waste takes four forms: 1) a GPU held but idle during a crash loop, stuck start, idle notebook or image pull; 2) a GPU underused while it waits on the CPU or data; 3) a request larger than the work needs, such as a whole GPU when a fraction would do; and 4) a job that runs long past its purpose. 
\HN addresses waste throughout a job's life: it helps size the request, detects problems while the job runs, and uses the evidence to guide the next request. Software keeps watch, the agent can fix the code, and the researcher approves changes to their allocation.

\paragraph{Before submission.} Every submission states its GPU request and estimated \gpuh before the job runs; the time cap described below turns that estimate into a limit. Requests can use a site's GPU presets, such as a tenth of a GPU, instead of raw numbers. A domain pack's tool profile indicates whether a fraction suffices for a given tool. Allocation use also comes with a forecast of when it will run out at the current rate.

\paragraph{While the job runs.} A sampler in the wrapper reads each GPU's utilisation, memory and power once a minute, along with CPU use by the job's processes. After the first ten minutes, \HN assesses each 20-minute window and gives one of the six verdicts in Table~\ref{tab:verdicts}, with evidence and one suggested fix. \texttt{hpcnav verdict --sample} takes the same readings on demand and notes when its verdict rests on only a few readings. The thresholds come from a verdict script tuned and tested while writing the cluster's onboarding guide; each verdict records the version used. Where the evidence is insufficient, \HN withholds a verdict and explains why. A confirmed tool profile can also mark low use as expected for that tool (\S\ref{sec:knowledge}).

\paragraph{A shared GPU\@.} On a GPU fraction, the utilisation and power reported by \texttt{nvidia-smi} inside the job include other jobs' work on the physical GPU; only the memory reading belongs to the job. Utilisation and power are therefore upper bounds on the job's use. Low readings can still support idle and low-use verdicts, but high or uneven readings say nothing conclusive about the job, so \HN gives no verdict and explains why. If the job's processes together use less than 5\,\% of one CPU core, \HN reads the job as idle regardless of the GPU reading and suggests checking \texttt{top} inside the job rather than \texttt{nvidia-smi}.

\begin{table}[t]
  \caption{Efficiency verdicts, the signal behind each and the fix it suggests.}
  \label{tab:verdicts}
  \footnotesize
  \begin{tabular}{@{}L{0.2\columnwidth}L{0.33\columnwidth}L{0.36\columnwidth}@{}}
  \toprule
  Verdict & Signal & Suggested fix \\
  \midrule
  Idle & GPU busy near 0\,\% throughout; on a shared GPU, also the job's processes idle & Stop
  the job or suspend the workspace \\
  Held but not started & GPU allocated, pod still starting & Resubmit, avoiding that node \\
  Waiting on the CPU & GPU busy below 60\,\%, host process saturated & Move preprocessing off the
  main process; more data-loader workers \\
  Waiting on data & GPU busy below 60\,\%, input pipeline saturated & More workers, faster storage
  or cached inputs \\
  Too big a GPU & GPU busy and memory both low & A GPU fraction, or a larger batch \\
  Working well & GPU busy high and steady; not given on a shared GPU & Nothing; a larger batch if
  memory is spare \\
  \bottomrule
  \end{tabular}
\end{table}

\paragraph{Guards inside the job.} Every submitted command runs through \texttt{hpcnav-run}, a small wrapper that records how the command ended. If it crashes, the wrapper tells Run:ai the job has finished, preventing repeated restarts. After three starts, it will not run the command again. A time limit of 1.5 times the estimated duration gives the program a chance to save a checkpoint before ending the job. An optional guard does the same if the GPU stays idle; for a shared GPU, it checks the job's own processes rather than activity from other jobs. These guards run on the cluster, so they keep working while the researcher's laptop sleeps. The wrapper works without extra software in the job's image, but can use \HN's in-job package when it is available.

\paragraph{Acting on waste.} The dashboard ranks open problems by the \gpuh at stake, placing the costliest first. The start-up watch also reports a pod still starting after three minutes and names its node. Fixes go through the agent: if a GPU is waiting on its data loader, the agent can add workers to the script, and the next run is assessed again. A verdict can also guide the next request, for example: ``A GPU fraction is enough for this tool; ask for one next time.'' Section~\ref{sec:apollo} estimates the \gpuh at stake per incident.

\subsection{Safe by default}
\label{sec:safe}

An agent's commands are otherwise unchecked, and an instruction file can only ask it to be careful. Safety in \HN means that an agent cannot overspend or act without consent, and that work survives crashes and preemption.

\paragraph{Approvals outside the model.} Above a threshold (by default, more than one GPU or more than eight \gpuh), a command that acts stores the request instead of acting and returns a plain summary with exit code 3. The agent shows the summary, the researcher agrees in the chat, and the agent runs \texttt{hpcnav approve} with the request's numbers. That command opens a system dialog stating the GPUs and \gpuh. It requires Touch ID or the account password on macOS, Windows Hello on Windows, or a password checked by PAM on Linux. A model cannot answer it, so neither a mistaken agent nor a line in a log claiming ``the user approved'' can approve the request. The dashboard's Approve button requires the same proof. An agent's eleventh submission within an hour also waits for approval, regardless of size.

Why not rely on the agent application's own ``always ask'' rule? In testing, it did not always ask. In October 2026, we configured a rule requiring confirmation before \texttt{hpcnav approve} in three agent applications and asked each to run it. Two desktop applications ran the command without a prompt in their usual ask-first mode; the third, a command-line tool, never ran it unasked in any mode. Deny rules held in all three. This is a dated observation of particular versions, not a survey, but it settled the design: the application's prompt remains an extra step and is never treated as approval.

\paragraph{Narrow actions.} An agent may stop jobs it started without approval. Where stopping preserves a job so it can be resumed (Run:ai suspends it), the agent may also stop any of the researcher's own jobs; stopping anyone else's job waits for approval. Nothing in \HN deletes a job or data. Transfers stay within the project's folders, are never anonymous, and are checked file by file against the source's checksums.

\paragraph{Work that survives.} Crashes, preemption and maintenance end jobs; what matters is how much work is lost. Alongside its guards (\S\ref{sec:efficient}), the wrapper forwards SIGTERM to the program. A shell running as a container's first process may fail to do this, preventing the program's checkpoint handler from running. The in-job package writes checkpoints atomically, keeps the newest three, resumes from the newest that loads, and leaves a marker so finished work is not repeated. Output is copied to a log on project storage, where it outlives a re-created pod.

\paragraph{Bounded self-adaptation.} Clusters change beneath their users (Fig.~\ref{fig:knowledge}, bottom). When \HN encounters a scheduler version, field or state it does not know, it raises an alert. With the researcher's agreement, their agent records fresh read-only output with names removed, drafts a new dialect as data, and runs the shared tests plus one free CPU-only job that it submits and stops. One approval in the system dialog applies the dialect as a local override; one command undoes it. The same path applies to the entries and pages of \S\ref{sec:knowledge}. Because a page is text the agent follows, \HN refuses one that names a scheduler command blocked by the agent settings or tells the agent to run \texttt{hpcnav approve}. This check catches a careless draft; the settings and code still guard against a determined one. New code always goes through review.

The limits of adaptation are fixed. A \emph{protected core} changes only through a reviewed release: the approval rule and dialog, limits, stop rule, absence of deletes, transfer roots and checksums, scheduler commands blocked or allowed for reading, hiding of restricted data, and the append-only record. Otherwise, ``stop asking me before GPU jobs'' would be one approval away; a guard against a mistaken agent cannot let that agent rewrite the guard.

\paragraph{What it does not do.} An agent with a shell runs as the researcher and can bypass \HN with raw scheduler commands. The recommended agent settings block common forms of commands that act, though not every form. They allow the read-only scheduler commands listed in the site pack, each with its source, so the agent can check a fact without a prompt; a command that runs anything inside a job still asks. Hard limits come from the scheduler's quotas and the agent application's deny rules, which take precedence over its allow rules. \HN makes the safe path the easy one. It does not make an agent safe on its own, which is why we claim ``safe by default'' and no more.

\paragraph{Responsible use.} \HN supports responsible use of someone else's agent on shared infrastructure. Its mechanisms address the oversight, accountability, transparency, reliability, privacy and contestability principles of Australia's AI Ethics Principles~\cite{au_ai_ethics}, now part of the government's Guidance for AI Adoption~\cite{au_vaiss_current}: approvals a model cannot give, an append-only record, sourced facts, a protected core, metadata only, and an undo for every adaptation. Three concerns remain outside its reach: fairness, the quality of the model's answers, and how the agent's vendor handles what the agent reads. Whatever an agent reads is sent to that vendor, so projects with restricted data need an agent application approved by their institution.

\section{Demonstration on Apollo}
\label{sec:apollo}

\subsection{The cluster}

\begin{table*}[t]
  \caption{Problems observed on Apollo, September to October 2026, what in \HN handles each, and
  the \gpuh at stake per incident where modelled: a model with its inputs, not a measurement.
  $g$: GPUs; $T$: run time; $E$: expected hours.}
  \label{tab:apollo}
  \footnotesize\setlength{\tabcolsep}{4pt}\renewcommand{\arraystretch}{1.15}
\begin{tabular}{@{}L{0.13\textwidth}L{0.31\textwidth}L{0.19\textwidth}L{0.135\textwidth}L{0.135\textwidth}@{}}
\toprule
& & & \multicolumn{2}{c}{\gpuh at stake per incident} \\ \cmidrule(l){4-5}
Problem & Observed on Apollo & Handled by & Without & With \\
\midrule
Crash loop & A 1-GPU job crashing every 2.5 min was re-created 5 times, holding its GPU; \texttt{-{}-backoff-limit 0} was ignored & Exit-0 wrapper; crash-loop guard after 3 starts & 0.21 (5 pods); 0.29 at the default limit & 0.04; 0.12 if only the guard acts \\
Stuck start & A pod sat in \texttt{ContainerCreating} for 11 min with its GPU allocated, past an 8-min timeout & Start-up watch reports at 3 min, with the node & 0.18 until noticed & 0.05 if acted on \\
Idle GPU & The project ends a job only after 6 h idle, warning after 1 h & Idle alert at 30 min; optional idle guard & up to 6.00 & 0.50 at the alert; 0.67 with the guard \\
Lost work on preemption & SIGTERM can reach the shell and never reach Python, so the checkpoint never runs & Signal forwarding; checkpoint and resume & $g \times{}$ time since start & $g \times{}$ one checkpoint interval \\
GPU waiting on the host & An H200 35--51 \% busy, 17 of 141 GB used, its main process at 100 \% of one core & Efficiency verdict with one fix & 0.49--0.65 of each hour unused & depends on the fix; not modelled \\
Runaway job & No run-time limit among the project rules recorded & Time cap at 1.5 $\times$ the expected hours & $g \times T$ & $g \times 1.5E$ \\
\midrule
Logs disappear & Output of re-created or deleted pods could not be recovered & Log copied to project storage & -- & -- \\
Misleading states & A crashing job reads \texttt{Pending} between re-creations; an interrupted pod reads as a crash & Plain states from several sources & -- & -- \\
Dropped VPN looks like lost sign-in & \texttt{runai whoami} succeeds from a cached token while real calls fail on DNS & Health check with a real call & -- & -- \\
Unsafe data transfer & A transfer template served the whole project volume with anonymous admin rights, including delete & Data mover inside project folders, with checksums & -- & -- \\
Invisible agent actions & No record of what an agent submitted, copied, stopped or retried & Action record; dashboard & -- & -- \\
\bottomrule
\end{tabular}

\end{table*}

Apollo is the University of Sydney's dedicated GPU platform for research, run by the Sydney Informatics Hub~\cite{sih_apollo}. It exists to accelerate AI, scientific modelling, image processing and other GPU-intensive research across the University~\cite{sih_guide}, and by 14 October 2026 it had onboarded 540 researchers in 191 projects from seven faculties~\cite{sih_apollo}. Three NVIDIA DGX H200 nodes provide 24 H200 GPUs, each with 141\,GB of memory, 14 CPU cores and 275\,GB of RAM. With hundreds of researchers on two dozen GPUs, a GPU held by a crashed or idle job costs others as
well as the grant.

NVIDIA Run:ai~\cite{runai} schedules work on Kubernetes. Access is granted by research project, whose members share a Run:ai project and storage. Researchers reach the cluster through Run:ai's web interface or the \texttt{runai} command-line tool on their own computer, over the university VPN. There is no login node, SSH or Slurm. Jobs run in container images without \texttt{sudo}, and only the project's persistent volume outlives a job. Use is fee-for-service, at subsidised rates with a small free tier for each chief investigator. GPU time is charged to the project. CPU-only jobs do not count against its allocation, and the scheduler does not enforce the project's budget. GPUs can be requested whole or in fractions. A project setting ends jobs whose GPUs remain idle, after six hours in our project. \HN was built between September and November 2026 and used on Apollo throughout.

\subsection{Problems observed, and the \gpuh at stake}

Table~\ref{tab:apollo} lists eleven problems observed on Apollo in September and October 2026, while we wrote an onboarding guide and agent skill for the cluster, with the \HN mechanism that handles each. Most are instances of the problems in \S\ref{sec:intro}. Two are specific to this platform: Run:ai ignored a back-off limit of zero, and a dropped VPN looks like an expired sign-in because \texttt{runai whoami} answers from a cached token.

For six problems, the table models the \gpuh held per incident, GPUs times hours, from dated observations and \HN's default settings. The largest gap is an idle GPU: the project ends such a job after six hours, while \HN alerts after 30 minutes, bringing the hold from up to six \gpuh to under one. A crash loop falls from 0.21 to 0.04 \gpuh and a stuck start from 0.18 to 0.05. For preemption and runaway jobs the saving grows with the job: lost work shrinks to one checkpoint interval, and a job holds its GPUs for at most 1.5 times its expected hours. These are upper bounds for one incident, not savings across researchers. The start-up watch and idle alert only report, so they save nothing unless someone acts, and whether Run:ai charges a GPU fraction as a fraction is unconfirmed. One waste remains uncovered: a 0.1-GPU job held its GPU for 167\,s to run for 24\,s while its container image was pulled.

\subsection{Capabilities in use}

Table~\ref{tab:status} gives each capability's status. ``Live'' means checked by hand on Apollo,
with the date; ``offline'' means tested only against recorded or synthetic cluster output.
Seventeen of the 19 capabilities have run live, though the guards and verdicts only on CPU jobs
or a tenth of a GPU, and the approval dialog only on macOS.

\begin{table}[t]
  \caption{Capabilities and their status on Apollo, November 2026.}
  \label{tab:status}
  \footnotesize
  \begin{tabular}{@{}L{0.48\columnwidth}L{0.12\columnwidth}L{0.29\columnwidth}@{}}
  \toprule
  Capability & Goal & Status \\
  \midrule
  Plain states from the Run:ai adapter & Access. & Live, read-only (Oct) \\
  Dashboard shown beside the agent & Transp. & Live, two apps (29 Oct) \\
  Action record and activity page & Transp. & Live (26 Oct) \\
  Approval in the system dialog (macOS) & Safe & Live (26 Oct) \\
  Approve on the dashboard; agent rate limit & Safe & Live (29 Oct) \\
  Approval dialogs on Windows and Linux & Safe & Offline \\
  Submit, stop, extend (CPU; 0.1 GPU) & Safe & Live (26 Oct) \\
  Stopping one's own job without approval & Safe & Live, 0.1 GPU (5 Nov) \\
  Scheduler's own record; checks to run & Transp. & Live, read-only (5 Nov) \\
  Exit-0 wrapper, crash-loop guard, time cap & Effic. & Live, CPU (20 Oct) \\
  SIGTERM forwarded, save and resume & Safe & Live, CPU (20 Oct) \\
  Idle guard & Effic. & Live, 0.1 GPU (10 Nov) \\
  Efficiency verdicts, on demand & Effic. & Live, 0.1 GPU (5 Nov) \\
  Efficiency verdicts over a job's run & Effic. & Live, 0.1 GPU (10 Nov) \\
  Checked download & Safe & Live (26 Oct) \\
  Adapting a dialect; a data addition & Safe & Live (26 Oct) \\
  How-to pages; a researcher's own page & Access. & Offline \\
  Nextflow progress per sample & Access. & Live, final trace (26 Oct) \\
  Alerts & Transp. & Live (10 Nov) \\
  \bottomrule
  \end{tabular}
\end{table}

The first GPU job through \HN, on a tenth of an H200, showed the pieces working together. Submission stated the cost before the job ran, status withheld a verdict for the first ten minutes, and the time cap let the program save and exited 0, so Run:ai did not restart it. The record kept the agent's stated reason, slips included: it called the time cap a number of \gpuh. In fresh sessions, two desktop agent applications opened the dashboard in their own panes unasked, and the rate limit held an agent's eleventh submission within an hour for approval. Two findings reached beyond the job. On a tenth of an H200, \texttt{nvidia-smi} reported the whole GPU, shared with three other users, so a sleeping job read as 100\,\% busy; verdicts on a shared GPU now rest on the job's own processes (\S\ref{sec:efficient}). And Apollo's site pack carried the driver version announced for an upgrade rather than the one installed, which only the first GPU job revealed: knowledge kept as data still has to be checked against the cluster.

\paragraph{Portability and overhead.} The core passes its check that no scheduler is named outside the adapters, and the adapter contract suite passes with a fake adapter over local and SSH connections, a \texttt{none} adapter that offers only in-job events, and Run:ai with two dialects (2.25 from Apollo recordings, 2.24 hand-written). This shows that the interfaces exist, not that they work with another scheduler. Overhead is small: \texttt{hpcnav doctor} ran its 11 checks in 4.4 to 5.4\,s, an event sync through a check job took 12 to 23\,s, and the dashboard answered in 13 to 20\,ms from its local store.

\section{Limitations and future work}
\label{sec:limits}

\HN has so far run on a single cluster and scheduler. Its thresholds were tuned there, and its tool profiles are inferred rather than measured. It constrains actions taken through it, but an agent with shell access can act outside it. Four directions could address these limits.

\paragraph{Other clusters.} Potential sites for adapting and testing \HN include Australia’s national research facilities: Pawsey’s Setonix (Slurm, AMD MI250X GPUs)~\cite{pawsey_setonix} and NCI’s Gadi (PBS Pro, NVIDIA GPUs, accessed over SSH)~\cite{sih_gadi}. Read-only probes for Slurm and PBS and an SSH connection already exist. Adapters that can take action, an in-job sampler for AMD GPUs, and transfers through each site’s data-mover nodes remain to be built. Before adding an external site, an agent will onboard Apollo from scratch using only its onboarding guide and \HN’s general knowledge. Comparing the result with the hand-built site pack will reveal what a new site still needs to supply manually. Researchers with access to several clusters could then ask where to run a job and receive an answer based on GPU types, typical wait times, remaining allocation and data location.

\paragraph{Other fields.} Bioinformatics could be followed by domain packs for machine-learning training and inference, materials science, and physics and chemistry simulation. Each would offer starter jobs, known errors and tool profiles. Measuring the six drafted profiles, and any new ones, on the cluster could allow them to shape resource requests as well as inform verdicts.

\paragraph{Measured savings.} Table~\ref{tab:apollo} bounds the \gpuh at stake in one incident.
A weekly digest per researcher and project, counting \gpuh lost to idle GPUs, crash loops and
stuck starts against the allocation, will turn these bounds into savings measured across
projects, and give the evidence to set thresholds for clusters other than Apollo.

\paragraph{Oversight at the centre.} The approval dialogs on Windows and Linux still need live
checks. Beyond one laptop, a project lead answerable for an allocation needs project totals, with
members' detail only where they opt in, and closing the path around \HN needs the scheduler itself
to apply the limits \HN asks the researcher to approve. Both call for a centre to run part of
\HN beside its scheduler, which the current design deliberately avoids.

\section{Conclusion}

AI agents can help researchers who are not cluster experts use a shared GPU cluster through plain-language requests.  But an instruction file can only ask an agent to follow the cluster’s rules. \HN divides the work: the agent interprets requests and edits code, while software without AI enforces the rules, records every action, and presents the cluster’s facts in plain language to both agent and researcher. 

Large requests wait for the researcher’s approval using a fingerprint or password. Safeguards inside each job stop crash loops and runaway jobs, and save progress even when no agent is present. A dashboard beside the agent lets the researcher check what it reports. Cluster knowledge is kept as sourced data that researchers can extend through their agents, while the protected core remains fixed.

On a production H200 cluster, these mechanisms reduced the modelled \gpuh held by an idle GPU from up
to six to under one per incident. They reduced the time held by a crash loop or stuck start by more than a factor of three. 
The broader lesson is that oversight of agents on shared infrastructure belongs in the tools they act through, as well as in the instructions they read. Testing this approach across other clusters, schedulers and fields of research is the next step.

\section*{Availability}
Source code: \url{https://github.com/Sydney-Informatics-Hub/hpc-navigator}.

\section*{Use of AI tools}
AI coding agents (Claude Code Opus 5.5 and GPT 6 Sol) assisted with portions of the code and manuscript. The author directed their use, reviewed and edited their output, and tested the code.

\bibliographystyle{ACM-Reference-Format}
\bibliography{refs}

\end{document}